# Towards Designing Intelligent Systems to Measure Inclusion, Reflection, and Authenticity in Deliberation

Francesco Veri*, Tannon Kew*, Gustavo Kreia Umbelino*, Andri Heimann*, Yuliia Parfenova*, Nenad Stojanović^, Gerold Schneider*, Daniel Kübler*

*University of Zurich, ^University of Geneva

Understanding *how* participants deliberate is critical to building effective technologies to support high-quality deliberations at scale. Yet, most research has focused on capturing and summarizing the *contents* of deliberation, and less on the *integrity* of the process. Prior work normatively defined deliberation integrity in terms of the principles of inclusion, authenticity, and reflection. Building on theories of deliberation and computational linguistics, we ask: *How might we design deliberation systems to empirically measure inclusion, authenticity, and reflection in deliberation at scale?* We created the *Deliberative Integrity Monitor* (DIM), a deliberation system that measures deliberation integrity using natural language processing and large language models. We deployed DIM in 47 online deliberations with 99 participants to understand the feasibility of automatically creating deliberation integrity reports. Our preliminary findings suggest that intelligent systems can be useful for measuring deliberation integrity, critical for increasing the value of deliberation outcomes.

## 1 INTRODUCTION

Human-computer interaction (HCI) and computer-supported cooperative work (CSCW) researchers are increasingly interested in using intelligent systems powered by artificial intelligence (AI), natural language processing (NLP), and large language models (LLMs) to augment deliberation [20, 25, 30, 35, 43–47]—collaborative, structured discussions where participants exchange arguments and make collective decisions. Deliberation is a critical democratic process in addressing pressing social issues, from the increasing costs of healthcare, to climate change [42], to minimizing the potential harm of AI systems [37, 38]. The integrity of the deliberation process is key to increasing the quality of its outcomes, including its relevance and usefulness for decision-making and can be conceptually understood as fidelity to the core normative ideals of deliberative democracy [5, 9].

As public institutions increasingly adopt digitally mediated and AI-supported mechanism for citizen participation, a central challenge is not only to scale participation but also to preserve the democratic quality of these processes. For public authorities relying on deliberative outcomes to inform policymaking, understanding how these outcomes were produced is essential. Automated monitoring of deliberative integrity could support procedural accountability by providing organizers, moderators, and decision makers with systemic evidence about the conditions under which deliberation takes place.

Assessing deliberation integrity is important for evaluating interventions, training moderators, and supporting trust in reports that inform decision-making. Drawing on prior research in political theory, we focus on three complementary principles *inclusion*, *authenticity*, and *reflection* [5–7]. That is, in a high-quality deliberation, we want to ensure that all relevant voices are heard (inclusion), that participants express their genuine views (authenticity), and that participants engage with diverse topics, values, and perspectives, enabling them to reconsider and form preferences through reasoned exchange (reflection).

However, integrated computational approaches to monitoring these principles together at scale remain limited. Prior HCI research has developed systems to support deliberation by capturing and summarizing discussions [3, 10, 14, 27], but few have captured data that allow researchers and practitioners to evaluate the integrity of the deliberation process. Some existing systems focus on settings such as project based courses [e.g., 26], rather than public deliberations in which selected citizens consider contentious policy issues such as affordable healthcare.

In this paper, we ask: *How might we design a deliberation system to empirically measure inclusion, authenticity, and reflection in deliberation at scale?* We present the *Deliberative Integrity Monitor* (DIM), a deliberation system designed to measure deliberation integrity at scale by identifying observable communicative patterns relevant to authenticity, reflection, and inclusion. We tested the feasibility of DIM using data from 47 real-world deliberations in Switzerland’s 2025 national citizens assembly on health costs. We found that DIM was useful for automatically creating complete first drafts of deliberation integrity reports. We also found that DIM reports most often accurately capture the content of the deliberation, which was assessed by three independent human coders. Our work contributes a preliminary design and evaluation of DIM, and a novel, theory-based approach for monitoring deliberative integrity at scale through computational proxy metrics that automatically assess inclusion, authenticity, and reflection.

# 2 BACKGROUND

## 2.1 Measuring the integrity of a deliberation process

Understanding the conditions under which deliberation was conducted, or the *integrity* of the deliberation process, is critical to increasing the trustworthiness, usefulness, and value of deliberation results. Prior work conceptualizes integrity of a deliberative process as fidelity to the basic ideals of deliberative democracy. Here, we focus on three core dimensions: *authenticity*, *inclusion*, and *reflection* [5, 7]. That is, in a high-quality deliberation, all relevant voices are heard (inclusion), participants express their genuine views (authenticity), and participants engage with diverse topics, values, and perspectives (reflection). Deliberative integrity concerns not only the quality of the arguments exchanged or the outcomes produced, but also the conditions under which these outcomes emerge. A deliberative process may produce coherent recommendations while marginalizing certain voices, constraining the genuine expression of preferences, or limiting engagement with alternative perspectives. Assessing integrity thus requires attention to whether participants have meaningful opportunities to contribute (inclusion), can express and reconsider their views without undue pressure or coercion (authenticity), and engage with a plurality of arguments and considerations (reflection). These dimensions are complementary, rather than exhaustive: integrity also encompasses the broader governance of mini-publics, including risks associated with their design and implementation [33]. DIM focuses specifically on the communicative conditions within deliberative sessions.

Existing approaches to assessing deliberative quality capture several aspects relevant to integrity, but an integrated scalable approach to monitoring these three dimensions remains underdeveloped. For example, the *Discourse Quality Index* (DQI), a widely used metric for deliberation quality, requires trained researchers to code observable behavior, such as the level and content of justifications, appeals to the common good, respect toward groups during the deliberation [40]. Although reliable, this approach is time consuming and resource-intensive, limiting its applicability to deliberation at scale. While automated approaches such as AQuA [e.g., 1], have been evaluated against human annotation, they primarily focus on discourse quality rather than the broader dimension of deliberative integrity, and their deployment in live deliberative processes remain largely unexplored.

We need an automated, systematic way of measuring deliberation integrity to ensure that attempts to scale up deliberation are successful. Such measures make it possible to manipulate deliberative features and assess whether interventions genuinely improve the quality of deliberation [31].

## 2.2 Deliberation tools in CSCW

HCI and CSCW researchers have designed deliberation systems to capture, analyze, and manage participant input [10–12, 14, 15, 41], and to help participants make better decisions [19, 21, 32, 47]. Online deliberation systems like *Decidim*[1] allow an unprecedented number of participants to deliberate online. As a result, the challenge of capturing and managing large amounts of participant input, and synthesizing them into actionable insights has been a focus among CSCW researchers [3, 10–12, 14, 27]. For example, *Voice to Vision* was recently developed to capture and synthesize participant input into insights to be shared with the community [12].

More recently, researchers have been interested in understanding the role of large language models (LLMs) in deliberation [8, 13, 16, 17, 20, 25, 35]. For example, *Help Me Reflect* was designed to offer participants text-based prompts during online deliberations to help them reflect on their opinions on a discussion topic [46].

[1] https://decidim.org/

While challenges of capturing and synthesizing participant input and helping participants make better decisions must be solved for deliberation to work at scale, these systems primarily use technology to make large-scale deliberation operationally feasible. Deliberative integrity concerns whether the deliberative process remain faithful to the core normative ideals of deliberative democracy as it scales.

Yet, few have designed systems that integrate indicators of the different dimensions of deliberative integrity. For example, HCI researchers have built tools to measure inclusion in deliberation, one aspect of integrity [26]. *IneqDetect* was designed to measure inclusion in classroom deliberations by analyzing discussion transcripts and measuring speaking time [26]. Other systems, such as *Help Me Reflect*, may support dimensions relevant to deliberative integrity, but they do not provide features to automatically monitor multiple dimensions of deliberative integrity together.

## 2.3 The Deliberative Integrity Monitor (DIM) system design

Inclusion, authenticity and reflection are normative properties that cannot be directly or exhaustively observed in conversational data. DIM therefore adopts a proxy-based approach: observable communicative patterns provide partial evidence about conditions that may support or undermine these principles. The proxies are design to identify potential strengths and vulnerabilities that warrant contextual interpretation. We operationalize the three dimensions through speaking time, topic modeling, and sentiment analysis, as follow:

1. *Inclusion via speaking time.* Turn-taking, speech length, and interruptions are tracked to assess whether participation is equitably distributed. Speaking time functions as a key proxy for inclusion by indicating the extent to which participants contribute to the discussion, and whether participation is equitably distributed across socio-demographic groups [26]. As shown in prior work, inequalities in speaking time often reflect broader social asymmetries (e.g., gender, age, education, ideology) [18]. Speaking time provides evidence about the distribution of opportunities to contribute, but equal speaking time alone does not establish that participants’ contributions receive equal consideration.

2. *Reflection via topic modeling.* Computational text analysis can capture the breadth and depth of issue engagement. Topic modeling provides a proxy relevant to reflection by identifying whether discussion encompasses diverse topics, values, and frames or concentrates on a narrow range of claims. We measure reflection by identifying the topics discussed through an LLM-based topic modeling [4, 29, 34] and assessing the diversity of arguments considered by each participant.
3. *Authenticity via sentiment analysis.* Authentic deliberation requires that participants can express and reconsider their views without undue pressure, intimidation, or coercion. Emotional expressions may offer indirect evidence about these communicative conditions. Research on negotiation shows that communicated anger can convey implicit threats and elicit concessions through perceived interpersonal pressure [39]. In political communication, fear of an opposing group is associated with greater willingness to self-censor, while anger and disgust are associated with greater endorsement of silencing political opponents [24] We use sentiment analysis [28, 36] as an exploratory proxy for communicative conditions relevant to authenticity, flagging persistent negativity, extreme polarization, or marked shifts in emotional expression, which may signal inauthentic interventions, potentially reflecting coercion, manipulation, or intimidation.

# 3 METHODS

We developed and deployed DIM across 47 online small-group deliberations between November 2024 and March 2025 as part of the Swiss citizens’ assembly on health costs [22]. Participants were randomly selected from a list of 27,000 residents of Switzerland, stratified to reflect key demographics such as age, gender, education, linguistic region, political participation, and political ideology. Detailed data on participant demographics can be found in Appendix A.1. The design ensured that the assembly was broadly representative of the Swiss population, capturing both social and political diversity. The deliberations happened across 4 sessions, where 99 randomly selected participants were split into small groups of 4-9 based on their preferred language (i.e., German, French, or Italian).

Each small group deliberation was audio recorded and transcribed with speaker diarization, then aggregated by session and language, and analyzed by DIM using NLP techniques (e.g., sentiment analysis, topic modeling) and LLM queries to identify themes at both the speaker and topic level [4, 29, 34]. We tested several models, including GPT-4o and free models from OpenRouter[2]. DIM was designed to generate summary reports in four languages (French, Italian, German, and English), making the results accessible across linguistic groups. These reports presented and discussed the key indicators of procedural integrity, linking computational proxies to the principles of authenticity, inclusion, and reflection. For the present analysis, we focus on the 37 German-speaking participants, who constituted the largest group.

We conducted a human evaluation of the system to assess the extent to which automated DIM reports accurately capture the content of deliberations. To do so, we generated two reports for each of three randomly selected sessions: one report was generated using a free model from OpenRouter and another using a state-of-the-art model available at the time of this analysis (i.e., Claude Sonnet 5). We then trained three independent human reviewers to watch the recordings and independently assess each section of the six automated reports against the corresponding deliberation, answering the question: *To what extent does this section accurately capture the deliberation?* They rated each section using the three category scale: (a) *completely accurate*, (b) *somewhat accurate/inaccurate*, (c) *completely inaccurate*. For sections rated (b) or (c), reviewers provided a brief written justification, answering: *In 1-3 sentences, what makes this section inaccurate?* One of the authors subsequently analyzed these explanations through two rounds of abductive coding to identify recurring types of inaccuracy. The evaluation addressed three questions (1) to what extent DIM reports correctly capture the content of the deliberation, (2) whether accuracy differs between models, and (3) which types of inaccuracies occur most frequently. See Appendix A.3 for a detailed analysis.

[2] https://openrouter.ai/openrouter/free

# 4 FINDINGS

We built and deployed the DIM in the Swiss citizens’ assembly to evaluate its deliberative integrity along three principles: inclusion, reflection, and authenticity. The DIM analysis suggests that the assembly achieved moderate to high levels of deliberative integrity. In the example report snippets shown below, inclusion in speaking time roughly matched the assembly composition, reflection was substantive and issue-diverse, and authenticity was high.

## 4.1 Inclusion

The report suggests that speaking time in terms of gender, ideology, political participation, and educational background in this session broadly mirrored the overall composition of the assembly. For example, male and female participants contributed almost equally to the total speaking time. These patterns suggest relatively balanced speaking time across these socio-demographic categories, a condition relevant to inclusion.

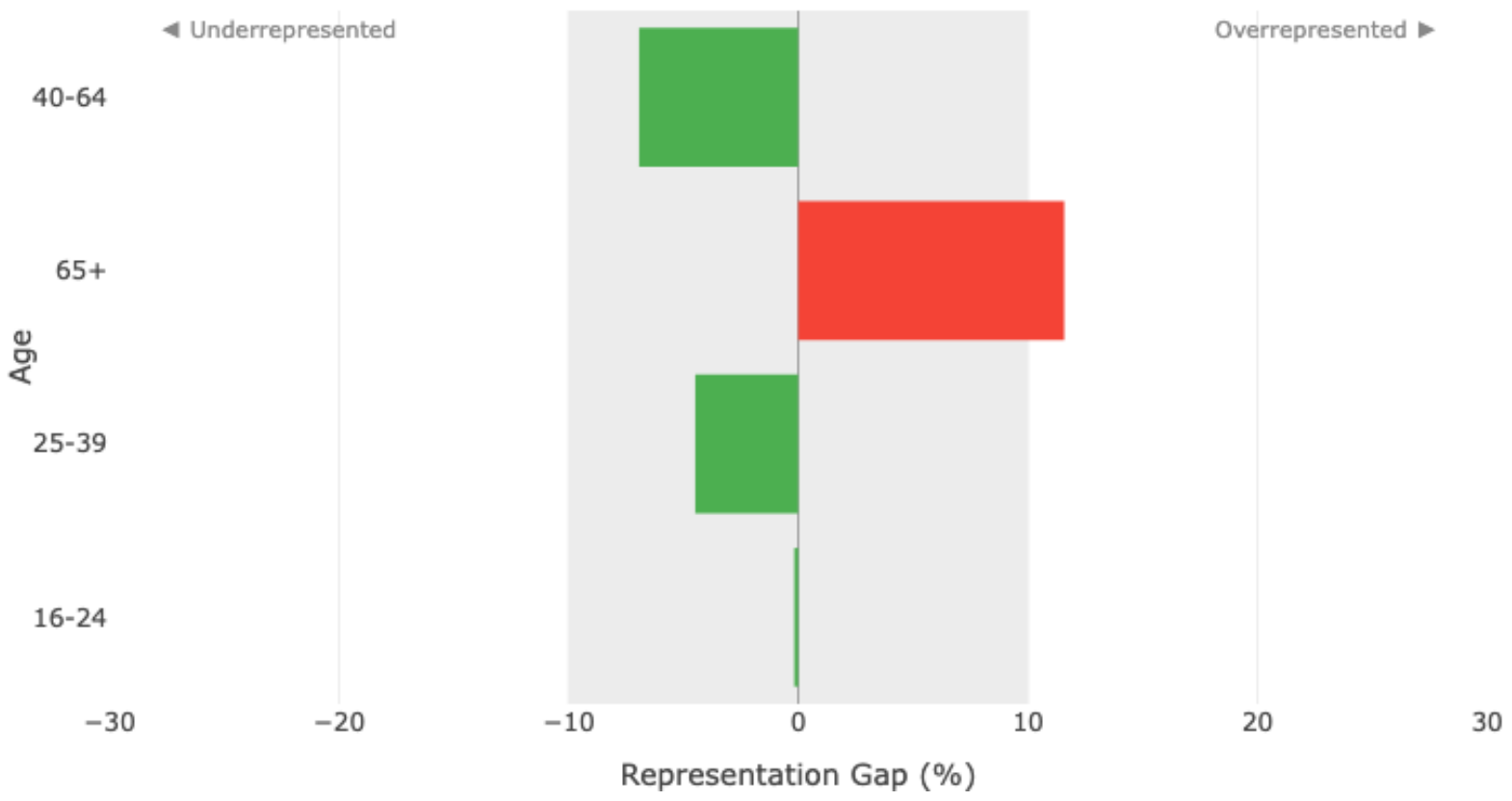

Figure 1: Representation gap between speaking time and number of participants by age suggests that the 65+ age group were overrepresented by over 10% compared to the other age groups.

However, we also found that older participants (65+) dominated the discussion compared to other age groups. This finding suggests that moderators can be trained to increase inclusion in terms of age by, for example, prompting young participants for their opinions more often than older participants.

## 4.2 Reflection

We found through topic modeling that participants engaged with a plurality of topics, including *Health Prevention Policy Evaluation* (Topic 1), *Health Impacts of Food Advertising* (Topic 2), and *Sugar and Alcohol Taxation* (Topic 3). We also found that participants engaged across ideological positions, which suggests that the discussions were likely reflective (see Figure 2). That is, participants engaged with topics and positions they usually do not engage with outside of the deliberative environment.

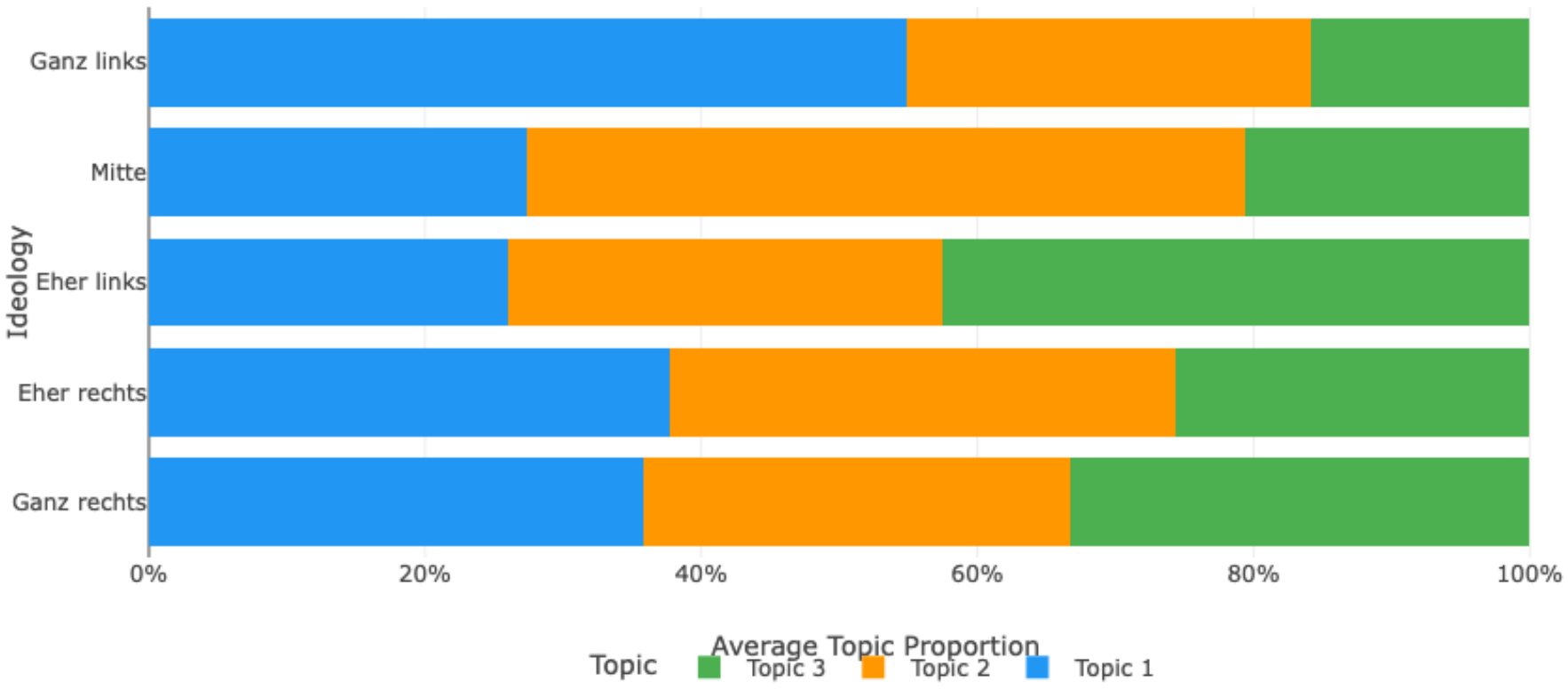

Figure 2: Participants across ideological positions engaged with all different topics. Translated from German, “ganz links” means far left, “mitte” means center, “eher links” means center-left, “eher rechts” means center-right, and “ganz rechts” means far right.

## 4.3 Authenticity

Sentiment analysis identified both negative (e.g., anger, fear) and positive (e.g., trust, joy) emotion-related linguistic markers across the session, with trust consistently among the most prevalent categories (see Figure 3).

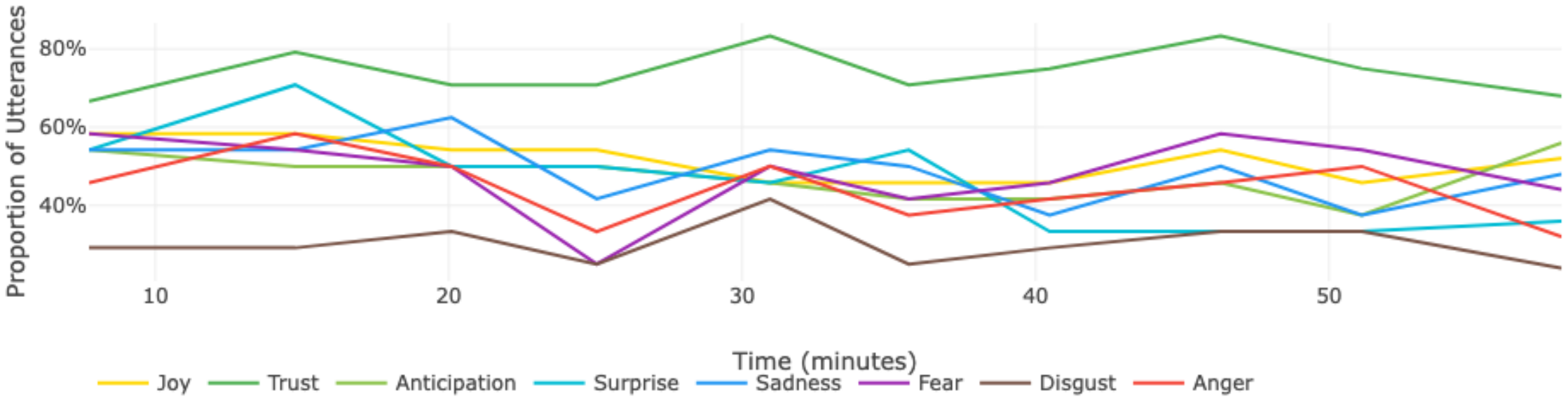

Figure 3: Variation in emotion-related linguistic markers across the deliberation provides contextual information about communicative conditions relevant to authenticity.

The sentiment analysis suggests that participants had an authentic deliberation due to the lack of excessive negativity, extreme polarization, or abrupt shifts in tone. The coexistence of positive, negative, and neutral sentiments, indicates a deliberative environment in which participants can express disagreement, ambivalence, and support without strong pressure toward a single sentiment.

## 4.4 Preliminary system evaluation

We found that DIM reports most often accurately capture the content of the deliberation. In total, 70% of the 270 report sections assessed were rated as *completely accurate*, 28% as *somewhat accurate/inaccurate*, and 2% as *completely inaccurate*. The average level of agreement between pairs of coders was *fair* as indicated by a prevalence and bias-adjusted Kappa statistic (average PABAK = 0.35, ranging between 0.32 and 0.38) [2, 23]. We used the adjusted statistic because most sections were rated as *completely accurate*. This finding suggests that readers of automated deliberation reports might agree on the general accuracy of the report but disagree on which sections may contain inaccurate content.

The most common kinds of inaccuracies identified included *overblown claims* (e.g. the report amplified content that was subtle during the discussion), which appeared in 22 of the 80 coded sections (28%), and *hallucinations* (i.e., the report included content that was not in the discussion), which appeared in 12 sections (15%). For example, one of the identified overblown claims found in a report (B) produced by a state-of-the-art model was: *“[…] this* *pattern reflects a deliberation climate characterized by high emotional intensity […]”* when the reviewer (R2) noted: *“I did not sense high emotional intensity,”* after watching the session recording (Session 04 Report B, R2). Discussions about overblown claims were common during debriefs with reviewers. An example of hallucination included: “*The group frequently moved from lamenting the current lack of measurable outcomes to proposing concrete reforms […]*” when the reviewer noted: *“There were no real proposals made” (*R2). This finding suggests that while automated deliberation reports are generally accurate, different kinds of inaccuracies can widely shift the tone and interpretation of the deliberation.

We also found no meaningful difference in the number of accurate sections between free and state-of-the-art models. A majority of reviewers flagged 10 out of the 45 report sections (22%) generated by the state-of-the-art model as *somewhat* or *completely inaccurate*. Similarly, a majority of reviewers flagged inaccuracies in 12 report sections (27%) generated by the free model. Anecdotally, reviewers preferred to read reports generated by the state-of-the-art model as it was “easier to read.” While further work is required to understand whether and why this is the case, this preliminary finding suggests that off-the-shelf free models might generate deliberation reports as accurately as state-of-the-art models.

# 5 DISCUSSION

We found that DIM could automatically generate reports on communicative conditions relevant to inclusion, reflection, and authenticity. Our results provide preliminary evidence of the feasibility of monitoring deliberative integrity at scale, extending deliberation systems beyond content capture and summarization through theory-informed computational proxies based on NLP and LLMs: speaking time, topic modeling, and sentiment analysis. The human evaluation supports the feasibility of draft report generation rather than directly validating the three normative constructs. In particular, the exaggerated interpretation of emotional intensity illustrates why computationally identified patterns require contextual assessment.

For digital government, the practical contribution of DIM is its potential to support procedural accountability. Organizers and moderators could use reports to identify participation imbalances, narrow topic engagement, or emotionally charged passages that warrant closer examination. Public institutions could also use such reports, alongside other evidence, to document the conditions under which citizens’ recommendations were developed. DIM should support rather than replace human interpretation and oversight; its reports should not be used as stand-alone judgments of the legitimacy of a process or of individual participants’ sincerity.

## 5.1 Limitations and future work

This preliminary work like any research is not without limitations. First, we offer preliminary evidence of the validity and usefulness of the deliberation integrity reports. Future work should validate whether and how deliberation organizers and researchers benefit from such reports through methods that allow for deeper understanding of the deliberation organizing process, such as interviews, design probes, and participatory research methods. This deeper exploration would also allow us to better understand how useful the automated methods are, especially given LLMs’ biases and tendencies to hallucinate.

Second, we deployed DIM in online deliberations in the multilingual Swiss context. This context allowed us to verify the feasibility of DIM in a multilingual, real-world setting and the online context allowed for easy access to relatively clear deliberation transcripts. Future work should explore deliberation integrity in face-to-face contexts, where high-quality transcripts are more difficult to obtain.

Third, DIM used LLMs in their default configurations to generate automatic summaries of the analyses. Future work should explore which models and prompting strategies are most reliable for summarization of deliberation integrity.

Fourth, we used sentiment analysis and topic modeling as computational proxies for reflection and authenticity. While these are appropriate proxies, they still benefit from manual tunning for specific topics. Future work should explore other proxies and consider the inclusion of other integrity metrics, such as the respect among participants.

Lastly, it is also important to note the ethical implications of an automated deliberation integrity system. Through DIM, we ensured that all data fed into LLMs were collected with participants’ consent and anonymized. Yet, we need to better understand the extent to which participants are willing and comfortable having their data collected and processed by LLMs in high-risk, contentious political contexts.

## 6 CONCLUSION

The integrity of deliberation outcomes is directly dependent on the integrity of the deliberation process. While most deliberation systems focus on capturing and synthesizing deliberation outcomes through the content of discussions, we know little about how to automate the assessment of the integrity of the deliberation process. Knowing how to measure deliberation integrity is critical for researchers to understand the deliberative features that make deliberation work [31] and for practitioners to improve their practices such as by training moderators.

In this paper, we present the preliminary design and results of the *Deliberation Integrity Monitor* (DIM), a deliberation system designed to measure deliberation integrity through computational linguistics proxies of inclusion, reflection, and authenticity. We found that DIM was useful for creating complete drafts of deliberation integrity reports. Our work suggests that automatically measuring deliberation integrity through computational proxies is a promising future for deliberation systems because it helps researchers and practitioners to improve the deliberation process, which can lead to better, more useful decisions to complex problems, like the increasing costs of healthcare or climate change.

**Acknowledgement:** This research was supported by the Swiss National Science Foundation (SNSF) and Innosuisse (Grant No. 203596), and by the Fondation Mercator Suisse.

# A APPENDICES

## A.1 Participant demographics

We collected participants’ demographics through a pre-deliberation survey, which included questions about gender, age, education attainment, political ideology, voting frequency, and region of residence. In total, 99 participants participated in the deliberations, 50 male and 49 female:

Table A.1: Participants’ self-reported gender

| Age range | # of participants |
| --- | --- |
| Male | 50 |
| Female | 49 |

Thirteen participants were aged between 16-24 years, 24 between 25-39, 43 between 40-64, and 19 were 65 or older.

Table A.2: Participants’ self-reported age

| Age range | # of participants |
| --- | --- |
| 16-24 | 13 |
| 25-39 | 24 |
| 40-64 | 43 |
| 65 or older | 19 |

Twelve participants completed at least the compulsory education, 10 completed high school (Matura), 31 completed a vocational apprenticeship (Berufslehre in German), 18 completed a higher professional education (Höhere Berufsbildung in German), and 28 participants completed their bachelors, masters, or doctorate degrees.

Table A.3: Participants’ educational attainment

| Highest level of education completed | # of participants |
| --- | --- |
| Compulsory education (Obligatorische Schule) | 12 |
| High school (Matura) | 10 |
| Vocational apprenticeship (Berufslehre) | 31 |
| Higher professional education (Höhere Berufsbildung) | 18 |
| BA/MA/PhD | 28 |

Most participants (30) reported being in the center of the political ideology spectrum, followed by center-left (24), center-right (22), far left (12), and far right (11).

Table A.4: Participants’ self-reported political ideology

| Political ideology | # of participants |
| --- | --- |
| Far left | 12 |
| Center-left | 24 |
| Center | 30 |
| Center-right | 22 |
| Far right | 11 |

Most participants reported voting always in elections (27), followed by often (23), in half of the elections (19) or never (19), and rarely (11).

Table A.5: Participants’ self-reported voting frequency

| Voting frequency | # of participants |
|---|---|
| Always | 27 |
| Often | 23 |
| Half (1 in 2)[a] | 19 |
| Rarely | 11 |
| Never | 19 |

[a] Swiss citizens can vote, on average, four times a year.

There were 68 participants from urban communities, 18 from suburban, and 13 from rural communities.

Table A.6: Participants’ self-reported geographical community

| Geographical community | # of participants |
|---|---|
| Urban | 68 |
| Suburban | 18 |
| Rural | 13 |

Most participants reported living in a German-speaking region of the country, namely East (21), Northwest (22), and Central (17) regions. The French region had 23 representatives and the Italian 16.

Table A.7: Participants’ self-reported region of residence

| Language (national region) | # of participants |
|---|---|
| German (East) | 21 |
| German (Northwest) | 22 |
| German (Central) | 17 |

| Language (national region) | # of participants |
| --- | --- |
| French (Romandy) | 23 |
| Italian (Ticino) | 16 |

## A.2 Large Language Model Prompts

The automated deliberation integrity assessment was primarily performed by prompting an LLM with default configurations with task-specific queries and deliberation transcripts. The prompts used to analyze the transcripts were formatted using Jinja2 (.j2), which allows for placeholders for variables to build the final prompt. We used multiple prompts to build the final report (e.g., ideology analysis, question analysis), but we focused on topic modeling and the overall deliberative quality analysis in this paper, which we query once for each identified topic to allow the LLM to focus on a well-defined and constrained task as defined in the prompt instructions. The prompts the overall reasoning quality and for topic interpretation are presented below:

```
You are a political scientist specializing in deliberative democracy.
Analyze the transcript below and assess the quality of reasoning and argument
in this deliberation session.

Full transcript:
{{transcript}}

Your analysis should describe:
- How well participants supported their positions with reasons — whether claims
  were accompanied by clear justifications, or were mostly assertions without backing
```

- The types of evidence used: expert citations, statistical data, real-world examples,
  personal experiences, or analogical reasoning
- The logical coherence of arguments — whether participants reasoned consistently,
  identified relevant implications, and addressed counterarguments
- The overall depth and quality of argumentation: whether the discussion remained
  superficial or engaged substantively with the complexity of the issues
- Write about patterns and group dynamics only — do not
name or single out individual participants.

Write 2-3 paragraphs in plain prose — no bullet points, no markdown formatting,
no section headings. Focus on patterns across the group, not individual speakers.

Generate your response in {{language}}.

The prompt for LLM-based topic interpretation is below:

You are an expert in deliberative democracy and qualitative discourse analysis.
Based on the transcript and topic model results below, write an interpretation
for one identified topic.

## Session Context
Session: "{{session_title}}"

Date: {{date}}

Participants: {{n_participants}}

## Topic

{{topic_label}}: {{topic_keywords}}

## Anonymized Transcript

{{transcript}}

## Task

Write an interpretation of the topic above based on the transcript.

Your interpretation should:

- Open with 2-3 sentences summarizing the key points discussed on this topic, whether participants expressed agreement, disagreement, or mixed views, and the overall sentiment (positive, negative, or neutral)
- Then map the main arguments raised, grouped into supporting and opposing positions. For each argument note: what was claimed, what evidence or justification was offered, and how frequently it appeared in the discussion. If responses or counter-responses to an argument are visible in the transcript, note them briefly.

Format your response as follows. Use the ### headers exactly as shown — they are required for correct rendering. Do NOT add any title or topic label.

```
[2-3 sentence summary paragraph]

### Supporting arguments
[bullet list of pro arguments, each with evidence/justification and frequency]

### Opposing arguments
[bullet list of con arguments, each with evidence/justification and frequency]

If there are no clear opposing or supporting arguments (e.g. purely factual or
procedural discussion), omit the relevant heading.

Generate your response in {{language}}.
```

### A.3 Extended preliminary system evaluation

We generated two reports per session for the evaluation and randomly assigned a letter to the report (i.e., A or B). Three German-speaking, independent raters (IRs) were trained by completing a full task for one report of a randomly selected section. The goal of this analysis is to assess the extent to which automated reports accurately capture and synthesize the content of deliberations (i.e., large group discussions). IRs were instructed to review the discussion and assess each subsection of a report. Each IR was assigned 3 sessions and assess 6 reports (two reports per session, generated as described in the main text). They were explicitly instructed to not use AI to help summarize, answer the questions, or for any other assistance during this task.

For each session, IRs were instructed to watch the session recording carefully. The length of the recordings varied between 27 and 58 minutes. They were also given the session transcripts in German, which ranged from 2,642 and 5,537 words. Then, for each subsection in the report, they were instructed to read the subsection and answer the questions in an individual Excel assessment file: *To what extent does this section accurately capture the deliberation? Select one of the options: (a), (b), or (c).* Then, if they selected (b) or (c): *In 1-3 sentences, what makes this section inaccurate? Write a brief explanation.* They completed this task twice for each session.

A summary of accuracy ratings across all reports and sections is presented on Table A.8.

Table A.8: Each of the 3 independent reviewers rated 90 sections, mostly as completely accurate

| Rating | Ratings | % |
| --- | --- | --- |
| (a) Completely accurate | 188 | 70% |
| (b) Somewhat accurate/inaccurate | 76 | 28% |
| (c) Completely inaccurate | 6 | 2% |

We assessed the agreement between raters using both Cohen’s Kappa (K) and the prevalence and bias-adjusted Kappa statistic [2, 23]. The summary of the pairwise agreement analysis is presented on Table A.9.

Table A.9: Pairwise agreement between independent reviewers

| Pair | # of sections | % agreement | Cohen's K | PABAK |
| --- | --- | --- | --- | --- |
| R1 vs R2 | 90 | 57% (51) | 0.15 | 0.35 |
| R1 vs R3 | 90 | 59% (53) | 0.02 | 0.38 |
| R2 vs R3 | 90 | 54% (49) | -0.02 | 0.32 |
| Mean across pairs | 90 | 57% | 0.05 (-0.02 to 0.15) | 0.35 (0.32 to 0.38) |

We followed an abductive coding process for coding the reasons for inaccuracies in the report sections. Reviewers flagged 82 sections as having some inaccuracy (rated either as b or c), 80 of which contained an explanation and were hence coded. One of the authors did one round coding using a combination of *in vivo* and inductive codes (e.g., *contradictory*, *overblown claim*) and deductive codes (e.g., *hallucination*). The same author completed a second round of coding to review and combine some of the codes. The most common codes are presented on Table A.9.

Table A.10: Most common types of inaccuracies flagged by reviewers

| Type of inaccuracy | Description | # of comments (%[a]) |
| --- | --- | --- |
| overblown claim | report amplified content that was subtle during the discussion | 22 (28%) |
| hallucination | report included content that was not in the discussion | 12 (15%) |
| topic overlap | topics in the report overlapped in content | 12 (15%) |
| text graphics mismatch | the content of the report text did not match the graphics presented | 8 (10%) |
| title description mismatch | the title of the report section does not match its content | 5 (6%) |
| missing important fact | report omitted discussion content or dynamics important for interpretation | 5 (6%) |

[a] Percentage calculated out of 80 coded comments

We compared the ratings of reports produced by free models and a state-of-the-art model (Claude Sonnet 5). The distribution of ratings across report sections is shown in Figure A.1.

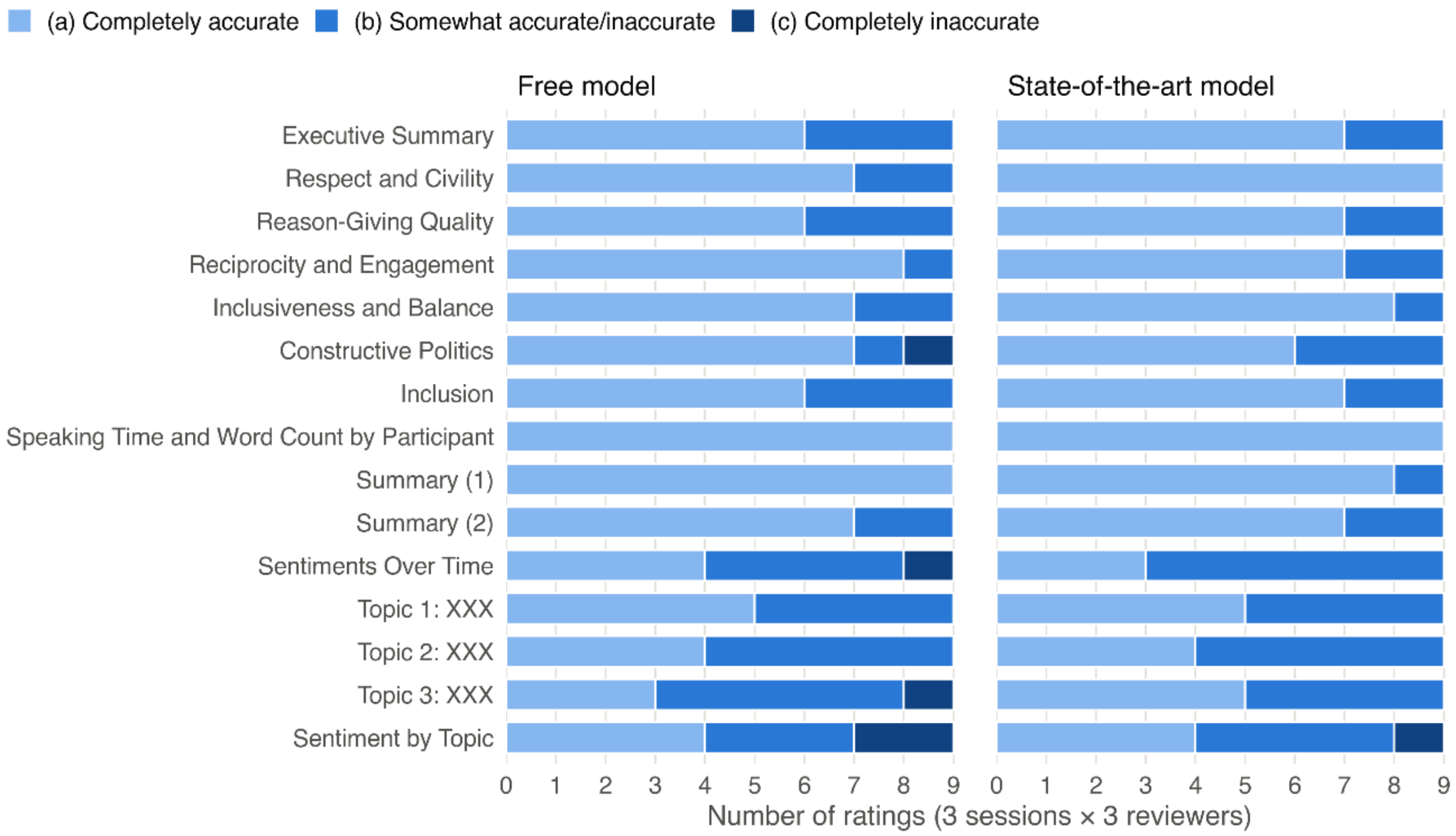

Figure A.1: Reviewers rated accuracy of reports generated by free models similarly to the state-of-the-art model.

We also found no consistent difference between the number of inaccuracies (i.e., sections rated either as somewhat accurate/inaccurate or completely inaccurate) flagged in reports generated by free models versus the state-of-the-art model, as shown in Figure A.2.

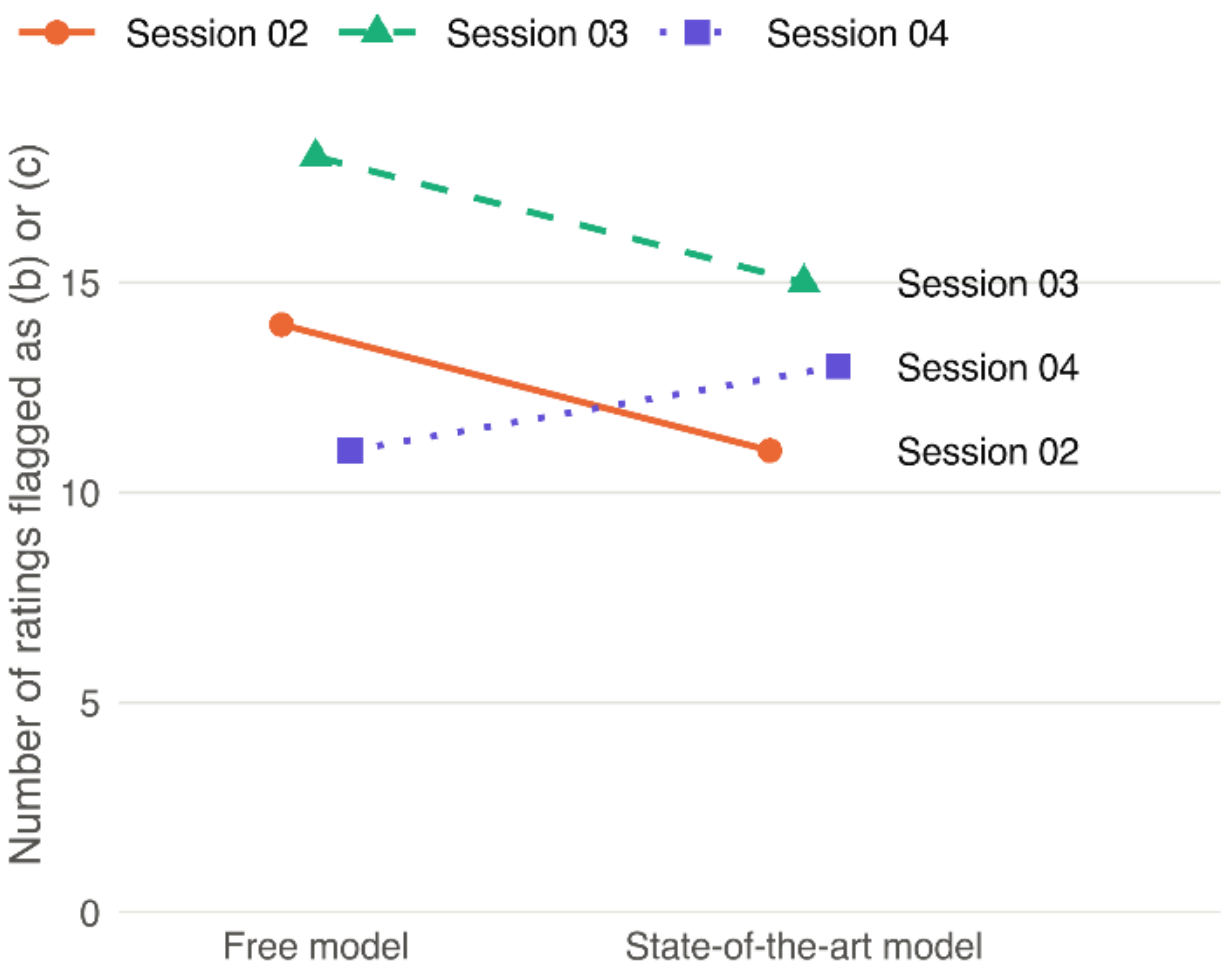

Figure A.2: Reviewers flagged less inaccuracies in reports generated by the state-of-the-art model in Session 02 and 03, but the opposite happened in Session 04.